\documentclass{webofc}

\usepackage[varg]{txfonts}   
\usepackage{hyperref}
\usepackage{url}
\usepackage{bm}
\hypersetup{colorlinks=true,citecolor=blue,urlcolor=blue,linkcolor=blue}
\begin{document}
\title{Insights into the $\bar{K} N$ interaction and $\Lambda (1405)$
  through model analysis of HAL QCD results}
%
%

\author{\firstname{Takayasu} \lastname{Sekihara}\inst{1}\fnsep\thanks{\email{sekihara@kpu.ac.jp}} \and
  \firstname{Kei} \lastname{Fujiwara}\inst{1}
}

\institute{Graduate School of Life and Environmental Sciences, Kyoto
  Prefectural University, Sakyo-ku, Kyoto 606-8522, Japan}

\abstract{

  The HAL QCD method has been established as a reliable method to
  evaluate hadron-hadron potentials directly from lattice QCD
  simulations.  However, in the $\bar{K} N$ potential, singular
  behavior around the origin was observed in the HAL QCD method. In
  order to clarify the cause of such behavior in the HAL QCD method,
  we derived a formula to calculate the R-correlators and local
  potentials in an effective model of hadron-hadron interaction and
  examined whether the model reproduces the singular HAL QCD $\bar{K}
  N$ potential.
  Consequently, we could not reproduce the singular behavior using the
  parameter sets examined in the present study.
}
\maketitle
\section{Introduction}
\label{sec:Intro}

Hadron-hadron interactions have been one of the most important topics in
hadron physics, because they contain information on the quark dynamics
inside hadrons~\cite{Sekihara:2023ihc}, which serves as a hint to
understand the fundamental theory of strong interaction, quantum
chromodynamics (QCD).  Among various pairs of two hadrons, the
$\bar{K} N$ system is one of the most interesting.  It is well known
that the $\bar{K} N$ interaction is strongly attractive and, as
suggested in the chiral unitary model, dynamically generates the
$\Lambda (1405)$ resonance~\cite{Hyodo:2011ur},
\cite{Sekihara:2014kya}.

Hadron-hadron interactions have been studied in lattice QCD simulations
as well.  In particular, the HAL QCD method has been established as a
reliable method to evaluate hadron-hadron potentials directly from
lattice QCD simulations~\cite{Aoki:2012tk}.  However, for the $\bar{K}
N$ potential, singular behavior around the origin was observed in the
HAL QCD method~\cite{Murakami:2023phq}, \cite{Murakami:2025oig}. In
order to clarify the cause of such behavior in the HAL QCD method, we
derived a formula to calculate the R-correlators and local potentials
in an effective model of hadron-hadron
interactions~\cite{Sekihara:2026lbb}.  In this scheme, we can examine
whether the hadron-hadron interaction model can reproduce the singular
HAL QCD $\bar{K} N$ potential or not.

\section{Formulation}
\label{sec:Form}

The key quantity of the HAL QCD method is the so-called R-correlator.
In the $\bar{K} N$ potential case, the R-correlator is defined by the
correlation function for the transition from a bare $\Lambda _{0}$ to a
meson ($M$)-baryon ($B$) scattering state~\cite{Murakami:2023phq}:
\begin{equation}
  R ( t , r )
  = \frac{\langle M ( t + t_{0} , \bm{r} + \bm{x} ) B ( t + t_{0} , \bm{x} )
    \bar{J} ( t_{0} ) \rangle}{C_{M} ( t ) C_{B} ( t )} .
  \label{eq:R}
\end{equation}
Here, $M ( t , \bm{x} )$ and $B ( t , \bm{x} )$ are operators for the
meson and baryon, respectively, $\bar{J} ( t_{0} )$ is the source
operator for the bare $\Lambda _{0}$, and $C_{M} ( t )$ and $C_{B} ( t
)$ are two-point correlation functions for the meson and baryon,
respectively.  Once the R-correlator is obtained, the meson-baryon
local potential can be evaluated at the leading order of the
derivative (or velocity) expansion of the interaction term:
\begin{equation}
  V_{\rm HAL} ( r )
  \equiv \frac{1}{R ( t , r )}
  \left ( \frac{1}{2 \mu} \bm{\nabla}^{2} - \frac{\partial}{\partial t}
  + \frac{1 + 3 \delta ^{2}}{8 \mu} \frac{\partial ^{2}}{\partial t^{2}}
  \right ) R ( t , r )
  \label{eq:VHAL}
\end{equation}
where $\mu \equiv m_{M} m_{B} / ( m_{M} + m_{B} )$ and $\delta \equiv
( m_{M} - m_{B} ) / ( m_{M} + m_{B} )$ with the meson and baryon
masses $m_{M}$ and $m_{B}$, respectively.  When the system has a bound
state, such as the $\Lambda (1405)$ in the $\bar{K} N$ system, we expect
that this meson-baryon local potential is strongly attractive and
generates this bound state.

\begin{figure}[t]
  \centering
  \sidecaption
  \includegraphics[scale=1.0,clip]{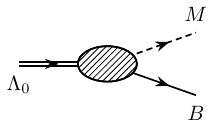}
  \caption{Diagrammatic expression of the transition amplitude $\Gamma
    ( W , p )$ from the bare state ($\Lambda _{0}$) to the meson
    ($M$)-baryon ($B$) scattering state.}
  \label{fig:diag}       
\end{figure}

Besides in lattice QCD simulations, we can evaluate the
R-correlator~\eqref{eq:R} in effective models of hadron-hadron
interactions~\cite{Sekihara:2026lbb}.  Namely, by using the transition
amplitude $\Gamma ( W , p )$ from the bare state $\Lambda _{0}$ to the
meson-baryon $M B$ scattering state with the center-of-mass energy $W$
and relative momentum $p$ (see figure~\ref{fig:diag}), we have
\begin{equation}
  R ( t , r )
  = e^{- ( M_{\rm B} - M_{\rm th} ) t} \Phi _{\rm B0} ( r )
  - \frac{1}{\pi} \int _{M_{\rm th}}^{\infty} d W
  \frac{e^{- ( W - M_{\rm th} ) t} \mathrm{Im} \Phi _{\rm 0} ( W , r )}{W - M_{0}}
\end{equation}
with the threshold energy $M_{\rm th} = m_{M} + m_{B}$, bare $\Lambda
_{0}$ mass $M_{0}$, and
\begin{equation}
  \Phi _{\rm B0} ( r )
  = \frac{\gamma _{0}}{M_{\rm B} - M_{0}}
  \int _{0}^{\infty} d p \frac{p^{2}}{2 \pi ^{2}}
  \frac{m_{M} m_{B}}{\mathcal{E}_{M} ( p ) \mathcal{E}_{B} ( p )}
  \frac{j_{0} ( p r ) \gamma ( p )}{M_{\rm B} - \mathcal{E}_{M} ( p )
    - \mathcal{E}_{B} ( p )} , 
\end{equation}
\begin{equation}
  \Phi _{0} ( W , r )
  = \int _{0}^{\infty} d p \frac{p^{2}}{2 \pi ^{2}}
  \frac{m_{M} m_{B}}{\mathcal{E}_{M} ( p ) \mathcal{E}_{B} ( p )}
  \frac{j_{0} ( p r ) \Gamma ( W , p )}{W - \mathcal{E}_{M} ( p )
    - \mathcal{E}_{B} ( p ) + i 0} .
\end{equation}
Here, $\gamma _{0} \gamma ( p )$ is the residue of the pole of the
amplitude $\Gamma ( W , p )$ at the bound-state mass $W = M_{\rm B}$,
$\Gamma ( W , p ) \simeq \gamma _{0} \gamma ( p ) / ( W - M_{\rm B}
)$, $\mathcal{E}_{M, B} ( p ) \equiv \sqrt{m_{M, B}^{2} + p^{2}}$, and
$j_{0} ( x )$ is the spherical Bessel function.

The transition amplitude $\Gamma ( W , p )$ can be calculated with
a certain set of interactions.  In the present study, we employ the
following forms:
\begin{equation}
  V_{MB ( p ) \leftrightarrow \Lambda _{0}} 
  = g \exp \left ( - \frac{p^{2} b_{0}^{2}}{4} \right ) ,
  \quad
  V_{MB ( p ) \to MB ( p^{\prime} )} 
  = C [ \mathcal{E}_{M} ( p ) + \mathcal{E}_{M} ( p^{\prime} ) ]
  \exp \left ( - \frac{| \bm{p} - \bm{p}^{\prime} |^{2}
    b_{\rm L}^{2}}{4} \right ) ,
  \label{eq:Vint}
\end{equation}
for the $M B \leftrightarrow \Lambda _{0}$ transition and $M B \to M
B$ interaction, respectively.  We note that we examine a form of the
$M B \to M B$ interaction slightly different from that in
Ref.~\cite{Sekihara:2026lbb}: the factor $\mathcal{E}_{M} ( p ) +
\mathcal{E}_{M} ( p^{\prime} )$ in the $M B \to M B$ interaction is
motivated by the Weinberg-Tomozawa term of chiral dynamics.  The
interaction strengths $g$, $C$ and ranges $b_{0}$, $b_{\rm L}$ are the
model parameters for the interaction.

When we consider the system in lattice spacetime with periodic
boundary conditions, we discretize the momentum as
\begin{equation}
  \bm{p} = \frac{2 \pi}{N a} \bm{n}_{p} ,
  \quad
  \bm{n}_{p} = ( n_{p x} , n_{p y} , n_{p z} ) ,
  \quad
  n_{p i} = - \frac{N}{2} + 1 , - \frac{N}{2} + 2 , \ldots , \frac{N}{2}
  \quad
  ( i = x , y , z )
\end{equation}
with the lattice spacing $a$ and lattice size $N$.

\section{Numerical results}

\begin{table}
  \centering
  \caption{Parameters in the present model.}
  \label{tab:1}
  \begin{tabular}{lll}
    \hline
    & Set 1 & Set 2 
    \\
    \hline
    $C$ [GeV${}^{-3}$]
    & $-18.70$ & $0.0$ 
    \\
    $b_{\rm L}$ [fm]
    & $0.20$ & $0.20$ 
    \\
    $g$ [GeV${}^{-1/2}$]
    & $0.7143$ & $0.7143$ 
    \\
    $b_{0}$ [fm]
    & $0.20$ & $0.20$ 
    \\
    $M_{0}$ [MeV]
    & $3000.0$ & $1933.4$ 
    \\
    \hline
\end{tabular}
\end{table}

In the present study, we consider the case discussed in
Ref.~\cite{Murakami:2023phq}.  Namely, together with the negative-parity
meson at $m_{M} = 671.2$ MeV and the positive-parity baryon at
$m_{B} = 1488.8$ MeV, a physical negative-parity $\Lambda$ state
exists at $M_{\rm B} = 1923.4$ MeV as the ground state of the
meson-baryon system.  The lattice spacing is $a = 0.121$ fm and the
lattice size is $N = 32$ with periodic boundary conditions.
To generate the negative-parity $\Lambda$
state at $M_{\rm B} = 1923.4$ MeV, we employ two parameter sets
summarized in table~\ref{tab:1}.  On the one hand, Set 1 generates a
hadronic molecule-like bound state of mass $M_{\rm B} = 1923.4$
MeV with the so-called compositeness~\cite{Sekihara:2014kya} $X =
0.993$.  On the other hand, Set 2 generates an elementary-like state
of the same mass with the compositeness $X = 0.014$.

\begin{figure}[b]
  \centering
  \sidecaption
  \includegraphics[width=8cm,clip]{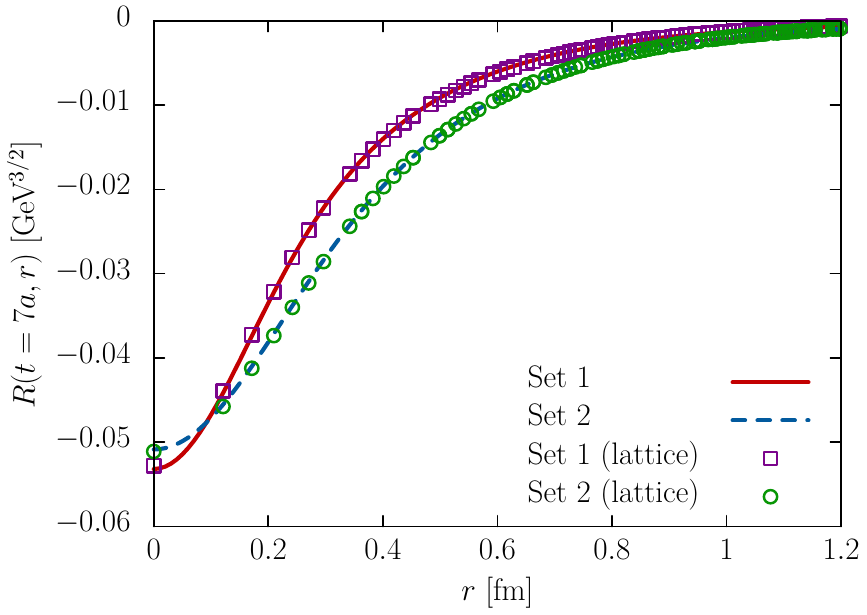}
  \caption{R-correlators in continuum and lattice spacetimes.  We
    employ the model parameters of Sets 1 and 2 in table~\ref{tab:1}.}
  \label{fig:Rcorr}
\end{figure}

With the two parameter sets, we calculate the R-correlators $R ( t , r
)$~\eqref{eq:R} in lattice as well as in continuum spacetime.
The results are shown in figure~\ref{fig:Rcorr}.  As one can see, both
parameter sets provide similar R-correlator behaviors, regardless of the
internal structure of the bound state, i.e., hadronic molecule-like or
elementary-like.  Furthermore, compared to the continuum spacetime
case, the lattice discretization brings only negligible effects.

\begin{figure}[t]
  \centering
  \sidecaption
  \includegraphics[width=8cm,clip]{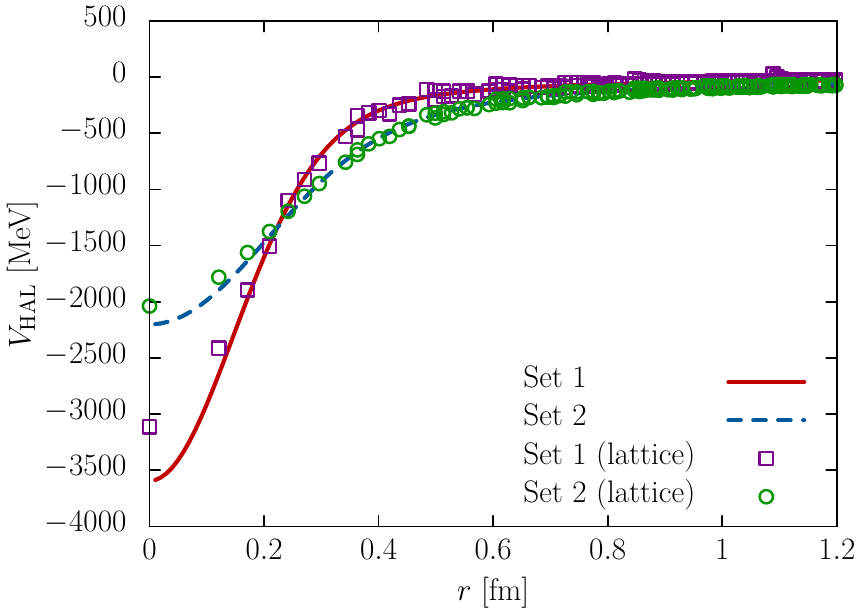}
  \caption{HAL QCD potentials in continuum and lattice spacetimes.  We
    employ the model parameters of Sets 1 and 2 in table~\ref{tab:1}.}
  \label{fig:VHAL}
\end{figure}

From the R-correlators, we can evaluate the HAL QCD local
potentials~\eqref{eq:VHAL}.  The results are shown in
figure~\ref{fig:VHAL}.  In both parameter sets, we obtain similar HAL
QCD potentials which are attractive enough to generate a bound state
at the mass $\sim 1900$ MeV.  Furthermore, compared to the continuum
spacetime case, the lattice discretization brings an observable
difference only around the origin of the potential.

Next, we search for the parameter set that brings the singular
behavior of the HAL QCD $\bar{K} N$ potential observed in
Ref.~\cite{Murakami:2023phq}.  However, with the interaction terms in
Eq.~\eqref{eq:Vint} and with the constraint that the bound state
exists at $M_{\rm B} = 1923.4$ MeV as the ground state of the system,
we cannot find such a parameter set.  In fact, the singular potential
in Ref.~\cite{Murakami:2023phq} was caused by the node of the
R-correlator, i.e., division by zero in Eq.~\eqref{eq:VHAL}.  On the
other hand, in the present model, the bound state contribution in the
R-correlator is so strong that the node from the scattering state, which
is orthogonal to the bound state, is completely removed.  We note that
the present $M B \to M B$ interaction term~\eqref{eq:Vint} is slightly
different from that in Ref.~\cite{Sekihara:2026lbb}.  This implies
that modification of the momentum dependence in the interaction term
is not the origin of the singular behavior observed in the HAL QCD
$\bar{K} N$ potential~\cite{Murakami:2023phq}.

\section{Summary}

The HAL QCD method has the potential to evaluate hadron-hadron
interactions directly from lattice QCD simulations.  However, the HAL
QCD method previously generated a singular $\bar{K} N$ potential.  To
understand the origin of this singularity, we derived a formula to
calculate HAL QCD quantities such as R-correlators and local
potentials in an effective model for hadron-hadron interactions.  By
using this formula, we investigated the origin of the singular
$\bar{K} N$ potential in the HAL QCD method.  However, we could not
find model parameters that reproduce the singular behavior of the
local potential.

%
%
%

\end{document}